\documentclass[amsmath,amssymb,aps,pra,twocolumn,superscriptaddress,nofootinbib,floatfix,10pt]{revtex4-2}
\usepackage{xcolor}
\usepackage{graphicx}
\usepackage{dcolumn}
\usepackage{bm}
\definecolor{darkBlue}{RGB}{21, 101, 192}	
\definecolor{darkGreen}{RGB}{46, 125, 50}   
\usepackage[citecolor=darkGreen,colorlinks=true,linkcolor=darkBlue,urlcolor=darkBlue]{hyperref}

\newcommand{\Ha}{\mathcal{H}}

\newcommand{\bound}{\mathcal{B}}
\newcommand{\dens}{\mathcal{D}}
\newcommand{\I}{\mathbb{I}}
\DeclareMathOperator{\Tr}{Tr}
\DeclareMathOperator{\swap}{\mathbb{S}}

\begin{document}

\title{Learning Verifiable Entanglement Witnesses in High-Dimensional Systems}

\author{Yasmin Bougammoura}
\email{yasmin.bougammoura@itp.uni-hannover.de}
\author{Martin Plávala}%
\email{martin.plavala@itp.uni-hannover.de}
\affiliation{Institute for Theoretical Physics, Leibniz University Hannover}

\begin{abstract}
There is no known analytical criterion to detect entanglement for quantum states of arbitrary dimension and entanglement detection is an active field of research in quantum information theory. Nonetheless, it can be tackled as a numerical optimization problem. It is possible to formulate a complete family of separability criteria for a given state, whose corresponding Semi-definite Programming algorithm attempts to answer the question. However, this approach becomes computationally intractable with increasing system size. We address previously intractable cases with a machine learning approach as an alternative numerical approximation method. We consider bipartite systems with a increasing number of qubits per party and we develop a deep learning method that, given a entangled quantum state, constructs its associated and verifiable entanglement witness. 
\end{abstract}

\maketitle

\section{Introduction}
Entanglement is a type of correlation with no classical counterpart \cite{horodecki2009quantum}, that can be characterized using many different methods \cite{guhne2009entanglement, friis2019entanglement}. Nonetheless, to distinguish whether a system is entangled or separable, also identified as the separability problem, is still considered a NP-hard problem \cite{gurvits2003classical}. A lot of progress has been done in investigating computational methods able to tackle the question of separability of a quantum state.

Among these methods, the rapid development of machine learning techniques has fostered a interdisciplinary domain of intersection between quantum information theory and machine learning. Recent results construct classifiers that predict the type of correlation using different quantum measures. In \cite{feng2024quantifying}, they find that quantum moments exhibit a stronger correlation with coherent information. In \cite{wang2025quantifying}, they quantify unknown multipartite entanglement using input features based on squared entanglement (SE) and outcome statistics data, produced by locally measuring target quantum states. Another approach uses expectation values of measurements as input features, and values of entanglement measures as labels to train an artificial neural network, that can predict entanglement for a new quantum state \cite{pan2024quantifying}. Similar methods employ other supervised machine learning techniques, like support vector machines, and neural networks' architectures to accomplish the entanglement detection task \cite{chen2022detecting,asif2023entanglement,luo2023detecting,greenwood2023machine,koutny2023deep}. However, almost all of the recent investigated machine learning methods construct classifiers that predict the quantity of entanglement or type of correlation up to a certain accuracy. In other words, they do not provide a verifiable proof of entanglement. Moreover, they mostly focus on small dimensions, where established methods could be used \cite{peres1996separability}.

In this work, we implement a machine learning approach based on a complete family of separability criteria formulated in \cite{doherty2004complete}. Given a entangled state, the method leverages automatic differentiation and neural networks to construct a verifiable entanglement witness. Verifiability arises by construction: we can explicitly check it is a entanglement witness, and we use machine learning methods to minimize its value on the given state. We first demonstrate our approach on the maximally entangled states, where we find entanglement witnesses for states with local dimension up to $2^6$ on personal computers, while for existing SDP solvers solving the same problem the ceiling is $2^3$. Furthermore, we run the model for local dimension $2^7$ on a GPU cluster in a few hours for a fixed number of iterations. We then consider states connected to existence of absolutely maximally entangled states and unextendible product basis, and finally we benchmark our methods on random noisy quantum states.

\section{Symmetric extensions as a test of separability}
In \cite{doherty2004complete}, the authors formulate a complete family of separability criteria as a set of tests based on symmetric extensions of a bipartite state. The set consists of a hierarchy, where each level of the hierarchy constitutes a test by itself. Passing a test is a necessary but not a sufficient condition for separability.
Namely, given a separable state
\begin{equation}
    \rho = \sum p_i |\psi_i\rangle\!\langle\psi_i|\otimes|\phi_i\rangle\!\langle\phi_i| \in \Ha_A \otimes \Ha_B,
\end{equation}
we can extend it by taking an arbitrary number of copies of subsystem A (or B) of the form
\begin{equation}
    \tilde\rho = \sum p_i |\psi_i\rangle\!\langle\psi_i|^{\otimes k}\otimes|\phi_i\rangle\!\langle\phi_i| \in \Ha_A^{\otimes k} \otimes \Ha_B.
\end{equation}
The so-constructed state is symmetric under any permutation of copies of subsystem A and is positive under partial transpositions. Furthermore, tracing out $k-1$ copies of $A$ returns the original state $\rho$. These properties define the so-called Positive under Partial Transposition symmetric extension of a separable state, in our case $\rho$.

Similarly, given a separable state, by construction, it is possible to find its $k$-extension, i.e. its symmetric extension at some level $k$ of the hierarchy, with $k$ the number of copies of one subsystem \cite{doherty2004complete}. Again, this $k$-symmetric extension is symmetric with respect to permutations of copies of a subsystem, and we can obtain the origin state by tracing out all of the $k-1$ copies. More interestingly for the scope of this work, every entangled state is guaranteed to fail the test at a finite point of the hierarchy. In particular, if we suppose that there exists a extension $\tilde\sigma_{AB}$ of a entangled state $\sigma_{AB}$ for all finite $k$, then we are constructing a compact set with marginal $\sigma_{AB}$. The sequence of $\{\tilde\sigma_{AB}\}_k$ with $k=1,2,...$ is a nested family in a symmetric state space, thus we can apply the quantum de Finetti theorem to show that the marginal $\sigma_{AB}$ of $\tilde\sigma_{AB^{\infty}}$ is separable: there's no k-symmetric extension for every $k$ respecting the above mentioned properties for a entangled state \cite{caves2002unknown}. Note that positivity under partial transpose is not necessary for the asymptotic convergence of the hierarchy \cite{aubrun2025monogamy}, but it improves the convergence at finite level.

The search for the extension $\tilde\rho$ of $\rho$ can be formulated as a optimization problem. The problem is solvable using Semi-definite Programming (SDP) and, specifically, the primal formulation of the problem looks for the extension $\tilde\rho$. When the primal problem is infeasible, its dual constructs the entanglement witness associated to the state.

Semi-definite programs optimize a linear function subject to linear matrix inequalities, which in our case translates to the following formulation of the search for the extension $\tilde \rho$.
Let $\bound(\Ha)$ denote the set of bounded Hermitian operators on $\Ha$, and $\dens(\Ha)$ is the set of density matrices. The search for the symmetric extension of $\rho$ corresponds to the primal semi-definite programming problem:
\begin{equation}
\begin{split}
\text{given} \: & \rho \in \dens(\Ha_A \otimes \Ha_B) \\
\text{find} \; & \tilde\rho \in \dens(\Ha_A \otimes \Ha_B \otimes \Ha_{A'}) \\
\text{such that} \; &  \tilde\rho \geq 0\\
& \frac{1}{2}(\Tr_A + \Tr_{A'})(\tilde\rho) = \rho, \\
\end{split}
\end{equation}
where the latter constraints is equivalent to enforcing the condition
\begin{equation}
    (\swap_{AA'} \otimes I_B) \tilde\rho (\swap_{AA'} \otimes I_B)=\tilde\rho,
\end{equation}
where $\swap$ is the swap operator, and
\begin{equation}
    \Tr_{A'}(\tilde\rho) = \rho.
\end{equation}

In order to obtain the dual formulation of the problem, we have to express the primal as a maximization rather than a feasibility problem. We maximize a real value $\mu$ such that $\tilde \rho \geq \mu \I$ and $\frac{1}{2}(\Tr_A + \Tr_{A'})(\tilde\rho) = \rho$. Then, we can compute the dual problem as 
\begin{equation}
\begin{split}
\text{given} \: & \rho \in \dens(\Ha_A \otimes \Ha_B) \\
\min_{W \in \bound(\Ha_A \otimes \Ha_B)} \; & \Tr(\rho W) \\
\text{such that} \; &  \frac{1}{2}[(\mathbb{I} \otimes W) + \swap(\mathbb{I} \otimes W)\swap] \geq 0 \\
& \Tr(W) = d
\end{split}
\label{eq:dual}
\end{equation}
where the first constraint represents the dual map of the partial trace constraint of the primal, and $d$ is the local dimension.
Note that in the case of a complete family of separability criteria, positivity is imposed also on the partial transpose of the state, resulting in the following dual problem:

\begin{equation}
\begin{split}
\text{given} \: & \rho \in \dens(\Ha_A \otimes \Ha_B) \\
\min_{\substack{W \in \bound(\Ha_A \otimes \Ha_B) \\ X,Y \in \bound(\Ha_A \otimes \Ha_B \otimes \Ha_A)}} \; & \Tr(\rho W) \\
\text{such that} \; &  \frac{1}{2}[(\mathbb{I} \otimes W) + \swap(\mathbb{I} \otimes W)\swap] =\\
&= X + Y^{T_A} \\
& X \geq 0 \\
& Y \geq 0 \\
& \Tr(W)= d 
\end{split}
\label{eq:dual-PPT}
\end{equation}

In this work, we consider a relaxation of the problem, where the constraint of the positivity on the partial transpose is implemented as:

\begin{equation}
\begin{split}
\text{given} \: & \rho \in \dens(\Ha_A \otimes \Ha_B) \\
\min_{W_1, W_2 \in \bound(\Ha_A \otimes \Ha_B)} \; & \Tr(\rho (W_1 + W_2)) \\
\text{such that} \; &  \frac{1}{2}[(\mathbb{I} \otimes W_1) + \swap(\mathbb{I} \otimes W_1)\swap] \geq 0 \\
& \frac{1}{2}[(\mathbb{I} \otimes W_2^{T_A}) + \swap(\mathbb{I} \otimes W_2^{T_A})\swap] \geq 0 \\
& \Tr(W_1 + W_2)= d
\end{split}
\label{eq:dual-ML}
\end{equation}

When the primal problem is infeasible, solving the dual means finding a operator W with a negative expectation value with respect to the non $k$-separable state $\rho$. In other words, it provides the construction of a certifiable entanglement witness associated to the given state $\rho$. As for the computational approach, we specifically implement the problem illustrated in Eq.~\eqref{eq:dual-ML}. The optimization runs iteratively, and as soon as we reach a negative violation of the objective function, we have found a good guess of a entanglement witness associated to the state.

The motivation behind using a machine learning approach arises from the fact that current solvers hit a scaling barrier in the dimension of the system: for example, the MOSEK solver cannot run for a system of local dimension $d = 2^3$, where $3$ is the number of qubits for each party. In this work, we develop a method that enforces the dual constraints by constructing the operator $W$ through a neural network and by minimizing the function $\Tr(\rho W)$ through gradient descent. This hybrid approach enables to scale the system to significantly higher local dimensions, while still yielding verifiable entanglement witnesses.

\section{Methods}
Machine learning methods usually consist of a forward and a backward pass. The forward pass constructs the objective function that we want to minimize or maximize, while the backward pass updates the parameters- or, the variables- we want to optimize over.
The pipeline runs the forward and backward passes for a full training loop of $N$ iterations or epochs. At each iteration, the forward pass constructs a suitable operator $\tilde W$ as a direct function of the output of the neural network. We enforce the constraints of Eq.~\eqref{eq:dual} over this initial guess $\tilde W$, and compute the loss function that we want to minimize according to the dual problem, where the loss function is the expected value of the entanglement witness with respect to the given entangled state, i.e. $\Tr(W\rho)$. A backpropagation pass updates the weights of the network in the direction of the gradients that minimize the loss function. The successive forward pass with the updated weights is run to obtain a new value of the cost function. The network is thus learning the optimal solution to the dual problem.

We run the algorithm for a fixed number of epochs and subsequently extract the first negative violation and the minimum loss value found. In fact, we are interested in the first negative violation of the function, i.e. the first occurrence of a negative expectation value of $\Tr(\rho W)$. At this point, by construction $W$ constitutes a certifiable entanglement witness for $\rho$.

At initialization of the algorithm, we construct $M$ vectors that form Monte Carlo points to approximate the initial guess of the operator $W$. Each vector $|v_i\rangle \in \Ha_A \otimes \Ha_B$ represents a randomly generated pure state that is used to construct a projector into the multiple qubits space that has the following form:
\begin{equation}
    \tilde W = \int_{S} f(\vec{v_i})|v_i\rangle\langle v_i| d v_i.
    \label{eq:int}
\end{equation}
Here, $f$ is a suitable function that we approximate with a neural network and each index $i$ represents a Monte Carlo point. The average over all points approximates the integral in Eq.~\eqref{eq:int}.

A concatenation of the vector $\vec v_i$ constitutes the input layer, followed by three linear layers, and eventually the network outputs $f(\vec v_i)$.
An initial guess $\tilde W$ of the operator is constructed as $\tilde{W} = \sum_{i=1}^M f(\vec v_i) |v_i\rangle \langle v_i|$, here $|v_i\rangle \langle v_i|$ is the projector onto the vector $\vec v_i$. A customized PyTorch function computes $m = \max(\mu_{\min}(\frac{1}{2}[(\mathbb{I} \otimes \tilde{W}) + \swap(\mathbb{I} \otimes \tilde{W})\swap],\mu_{\min}(\frac{1}{2}[(\mathbb{I} \otimes \tilde{W}^{T_A'}) + \swap(\mathbb{I} \otimes \tilde{W^{T_A'}})\swap])$, where $\mu_{\min}$ is the smallest eigenvalue of the dual constraint of the partial trace for $\tilde{W}$ and $\tilde W^{T_A'}$, respectively, computed using Lanczos algorithm. We introduce $W := \frac{d (\tilde{W} - m \I_{\Ha_A \otimes \Ha_B})}{\Tr(\tilde{W}) - m \dim(\Ha_{A} \otimes \Ha{B})} $. This ensures that
\begin{equation}
\begin{split}
    & \frac{1}{2}[(\mathbb{I} \otimes W) + \swap(\mathbb{I} \otimes W)\swap] = \\
    & = \frac{1}{2}[(\mathbb{I} \otimes \tilde{W}) + \swap(\mathbb{I} \otimes \tilde{W})\swap] - m \I_{\Ha_A \otimes \Ha_B} \geq 0
\end{split}
\end{equation}
and that $W$ is normalized, so that $\Tr(W) = d$ with $d = \dim(\Ha_A) = \dim(\Ha_B)$ in the cases we consider. The value of the cost function $\Tr(W \rho)$ is computed. By construction, $W$ is a feasible solution of the dual problem in Eq. \eqref{eq:dual-ML}, hence the value of the cost function is an upper bound of the true minimum.

In the backward pass, we use the gradients of the weights and biases of the neural network, previously stored in the computational graph during the forward pass, to compute the gradient of the loss function. We update the weights and biases according to the chain rule. The optimizer applies the gradients, and the loss function is minimized through the training loop that runs for $N$ iterations. 

The practical advantage of this approach is that we only need to compute the lowest eigenvalue of $\frac{1}{2}[(\mathbb{I} \otimes \tilde{W}) + \swap(\mathbb{I} \otimes \tilde{W})\swap]$ - or, $\frac{1}{2}[(\mathbb{I} \otimes \tilde W^{T_{A'}}) + \swap(\mathbb{I} \otimes \tilde W^{T_{A'}})\swap]$ -, which can be done efficiently and in a GPU-friendly way. The derivative of the lowest eigenvalue is the projector on the corresponding eigenvector, which can be computed again using GPU-friendly methods.

In general, this approach provides verifiable feasible solutions for constructing entanglement witnesses of bipartite entangled states for high total system dimensions. The certification of the entanglement witness is verified by construction: the entanglement witness constructed through the neural network respects the constraints of the dual problem of the SDP formulation in Eq.~\eqref{eq:dual-ML}.

\section{Maximally Entangled States}
We applied the model to maximally entangled states $|\phi_+\rangle = \frac{1}{2^{n/2}} \sum_{\mathbf{i} \in \{0,1\}^n} |\mathbf{i}\rangle_A |\mathbf{i}\rangle_B$ by steadily increasing the dimension of systems A and B by 1 qubit each, and we optimized the algorithm such that it could run for a number $n$ of qubits per party. To benchmark our own approach, we started by considering low-dimensional systems, thus the Bell state $|\phi^+\rangle$ for a bipartite 2-qubits system. For this 2-qubits state, we closely approximate the minimum found by the SDP method. Changing the learning rate scheduling influences in which direction and how the gradients move in the loss landscape. We tested different learning rate schedulers and the model was always able to attain similar results to the SDP. We are able to run it for up to 6 qubits per party locally on MacOS with a Apple M3 chip and 16 GB of RAM. Table~\ref{tab:table2} shows a comparison in dimension scaling with current SDP solvers. It is worth noting that the results of the neural network method are obtained over a fixed number of epochs for all dimensions. This should explain the slower convergence of the same algorithm architecture for more complex systems in terms of dimensions.

\begin{table}
\caption{\label{tab:table2}
This table shows the comparison between the SDP solver using MOSEK, QICS, SCS and our neural network implementation (NN). The SDPs solvers run on an Intel i7 processor with 32 GB RAM and runtime capped at one hour. The hardware on which our machine learning solver run is an Apple M3 processor and 16 GB RAM with a runtime cap of approximately 7 minutes,
1 hour and a half, and 3 hours for an optimization over 60 epochs of a system of 8, 10, and 12 qubits in total, respectively. For low dimensions, i.e. $n=1$, $n=2$, we achieve similar results. From $n=4$ to $n=6$ the algorithm outperforms the SDP, which cannot run on a local machine. CVOXPT and CLARABEL have similar performances to MOSEK.
}
\begin{ruledtabular}
\begin{tabular}{ccccc}
\textrm{$n$}&
\textrm{MOSEK}&
\textrm{QICS}&
\textrm{SCS}&
\textrm{NN}\\
\colrule
$1$  & -1 & -1 & -1 & -0.971\\
$2$ & -1 & -1 & -1 & -0.897 \\
$3$ & - & -1 & -1 & -0.665\\
$4$ & - & - & - & -0.204 \\
$5$ & - & - & - & -0.096\\
$6$ & - & - & - & -0.073\\
\end{tabular}
\end{ruledtabular}
\end{table}

Furthermore, it is possible to run the model on a cluster GPU for a 14 qubits bipartite system, i.e. 7 qubits per party. The loss value is $-0.000384$ and the registered running time is slightly more than 4 hours, for a total of $30$ epochs. The program run on a cluster with 4 NVIDIA H200 GPU cards and handled parallelization through different processors using the PyTorch 2.11.0+cu126 module. For maximally entangled states, our method breaks the scaling barrier of current solvers and is able to construct certifiable entanglement witnesses for a bipartite system of up to 12 qubits in total on a local machine.

\begin{figure}
\includegraphics[width=\columnwidth]{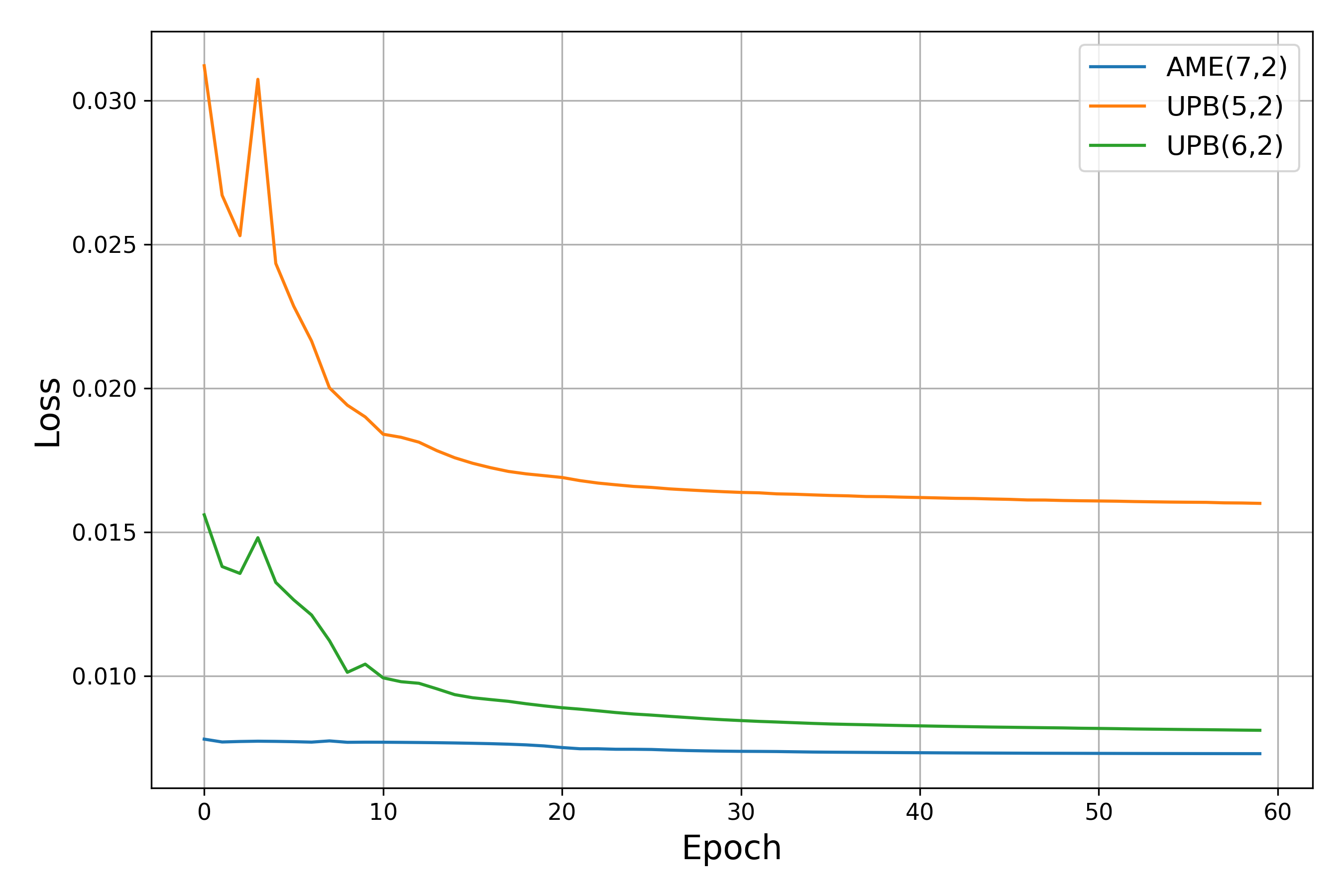}
\caption{\label{fig:loss_plot} Loss behaviour for the AME state and UPBs constructed states for 5 and 6 qubits per party, respectively. The AME state has a loss function that indicates a non-learning behaviour. A future work should investigate how the architecture of the network itself can be structured based on the complexity of the state.}
\end{figure}

\section{AME(7,2), UPBs}
We considered other types of states that are presented in this section. An absolutely maximally entangled state is a pure state on $n$ particles with a certain local dimension $k$ such that all marginals of $\lfloor \frac{n}{2} \rfloor$ particles are maximally mixed. It is proven that for seven qubits, such a state does not exist \cite{Huber2017AME7}. Thus, the state $\mathrm{AME}(7,2)$ must be bipartite entangled and has the following form:
\begin{equation}
    \begin{split}
        \omega = &\frac{113}{1119744} P_+^{\otimes 7} + \frac{17}{124416}\mathcal{P}[P_+^{\otimes 5}\otimes P_-^{\otimes 2}]\\
        & + \frac{1}{13824}\mathcal{P}[P_+^{\otimes 3} \otimes P_-^{\otimes 4}] + \frac{1}{1536}\mathcal{P}[P_+^{\otimes 1} \otimes P_-^{\otimes 6}]
    \end{split}
\end{equation}
where $\mathcal{P}$ is a sum over all permutations of the seven copies giving distinct terms, and $P_+ = \mathbb{I} - |\psi_-\rangle\langle\psi_-|$ and $P_- = |\psi_-\rangle\langle\psi_-|$, where $|\psi_-\rangle$ is the singlet state \cite{Yu2021marginal,stempin2026combining}.

On the other hand, a unextendible product basis (UPB) is a set of mutually orthogonal product states, whose orthogonal complement contains no product state. Then, it is possible to construct a bound entangled state as
\begin{equation}
    \rho_{UPB} := \mathcal{N}(\mathbb{I} - \sum_i |\phi_i\rangle \langle \phi_i|)
\end{equation}
with $\mathcal{N}$ indicating normalization. We constructed bound entangled states using UPB basis for bipartite systems of 5 and 6 qubits per party. The UPBs basis were generated using the 'GenTiles1' configuration \cite{divincenzo2003unextendible}.

We tested the algorithm on both the AME(7,2) and UPBs states and we haven't found a negative violation. This might be due to the fact that we restricted our investigation only to the second level of the hierarchy, i.e. when taking only one copy of system A. Nonetheless, this computational method was running in 10 hours for the AME state on a GPU cluster and in less than 10 minutes for UPBs locally. The loss behaviour for these states still converges as shown in Fig. ~\ref{fig:loss_plot}.

\section{Random Haar states}
\begin{figure}
\includegraphics[width=\columnwidth]{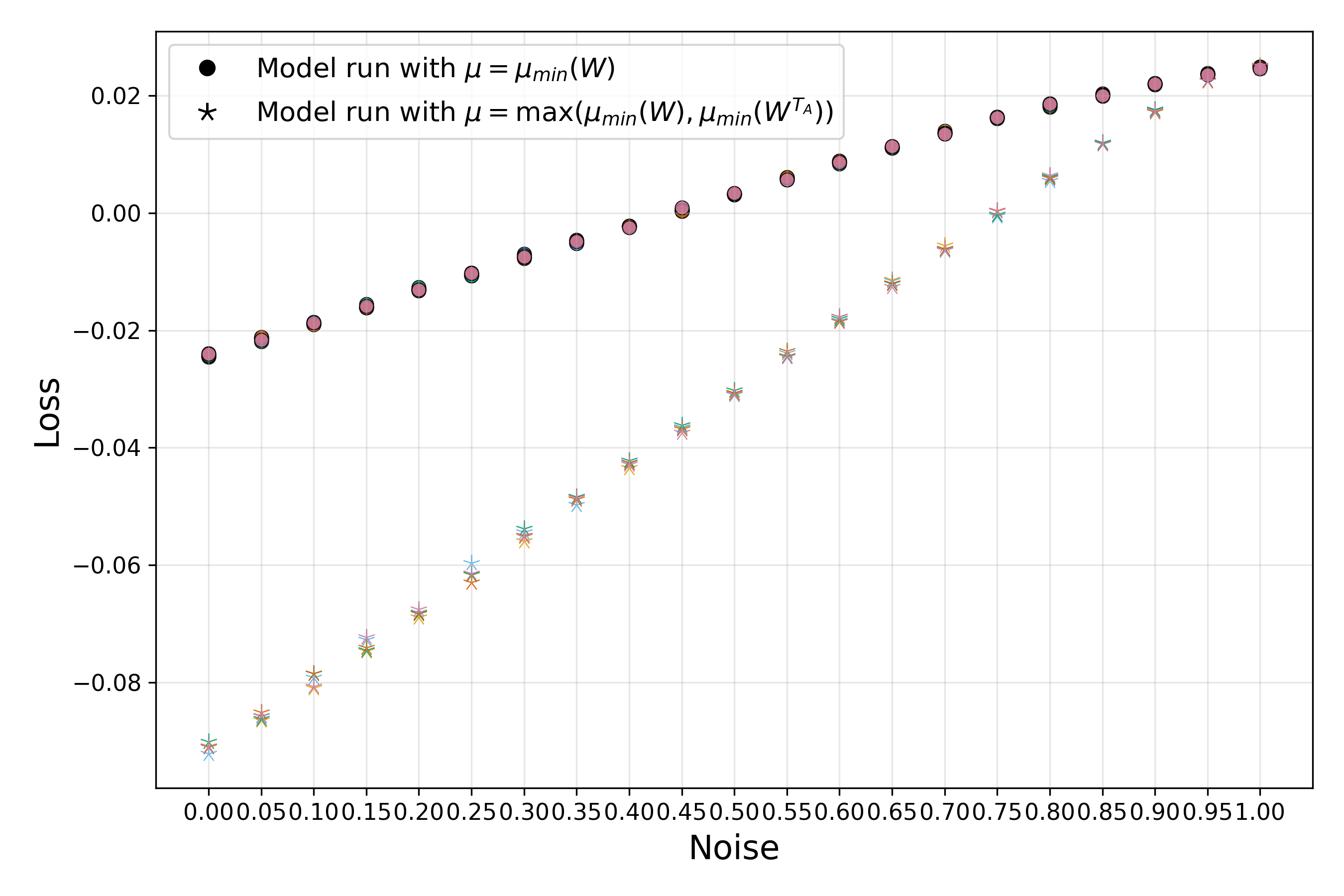}
\caption{\label{fig:Haar_states} The plot show the expected value of the entangled witness with respect to the generated state $\tau$. To each noise value correspond 10 runs of the algorithm: 5 runs computes the loss by taking the minimum eigenvalue $m$ of the dual map applied to $W$, and the other 5 by computing the minimum eigenvalue applied to its transpose.}
\end{figure}

Randomly generated pure states from a uniform, unitarily invariant distribution are likely entangled \cite{hayden2006aspects}. We generated random pure states for bipartite systems of 5 qubits per party. For each state $\rho$, we study the state constructed from taking different values of noise $p$ from between $[0,1]$:
\begin{equation}
    \tau = (1-p)\rho + p\sigma,
\end{equation}
where $\sigma$ is a mixed separable state. 
In the Fig.~\ref{fig:Haar_states}, we show the constructed entanglement witnesses for each noise and each state generated. The curve composed of lower values of the loss function results from Eq.~\eqref{eq:dual}, i.e. by imposing positivity on the partial transpose $W^{T_A}$, while higher values of the upper curve results from Eq. \eqref{eq:dual-ML}, by imposing the positivity constraint on $W$. In both cases, we still optimize the pipeline using our ML pipeline. The graph is intended to show how stronger is the constraint of PPT with respect to only a symmetric extension. The number of iterations was $N=30$, but the first negative violation occurred within the 10th iteration for most of the states being entangled. The total training time taken by running the model for all the randomly generated states was almost 3 hours, less than 2 minutes per state, and the registered peak memory usage in each iteration cycle around 1 GB.

\section{Conclusions}
Our machine learning approach, based on the hierarchy devised in \cite{doherty2004complete}, provides verifiable entanglement witnesses for high-dimensional states beyond the reach of available solvers. In fact, the Semi-Definite Programming (SDP) based solvers encounter a scale barrier when the system dimension is increasing: for a system's dimension of 10 qubits in total - 5 qubits per party ($n = 5$), it already becomes infeasible to run current solvers on a personal laptop, while our approach provides useful results in a computational time of minutes. Our approach broke this barrier by leveraging neural networks and automatic differentiation. Indeed, for comparable dimensions, we obtained similar results with respect to the SDP solver. Furthermore, this method was able to run locally for $n=3$ up to $n=6$, allowing us to increase the system's dimension and to construct a certifiable entanglement witness without incurring in software's crashes as per the equivalent SDP formulation. 
As mentioned earlier, it would be interesting to investigate whether and which different network's architectures are able to tackle more complex states in structure, and, thus, improve learning of the witness $W$. Moreover, in a future work it should be addressed the implementation of the PPT constraint as in the dual problem of Eq.~\eqref{eq:dual-PPT}, where the operator $X$ also has to be guessed.
\vspace{0.7cm}
\begin{acknowledgments}
We wish to thank for support in scientific discussion Nathaniel Johnston. Y.B. acknowledges the support of Deutsche Forschungsgemeinschaft (DFG) through the RTG 3158 Quantum Photonics for funding of the reasearch, and M.P. acknowledges support from the Niedersächsisches Ministerium für Wissenschaft und Kultur.
\end{acknowledgments}





\nocite{*}

\bibliography{apssamp}

@article{aubrun2025monogamy,
  title={Monogamy of entanglement between cones},
  author={Aubrun, Guillaume and M{\"u}ller-Hermes, Alexander and Pl{\'a}vala, Martin},
  journal={Mathematische Annalen},
  volume={391},
  number={1},
  pages={1591--1609},
  year={2025},
  doi={10.1007/s00208-024-02935-4}
}

@article{asif2023entanglement,
  title={Entanglement detection with artificial neural networks},
  author={Asif, Naema and Khalid, Uman and Khan, Awais and Duong, Trung Q and Shin, Hyundong},
  journal={Scientific Reports},
  volume={13},
  number={1},
  pages={1562},
  year={2023},
  publisher={Nature Publishing Group UK London},
  doi = {https://doi.org/10.1038/s41598-023-28745-3}
}

@article{caves2002unknown,
  title={{Unknown quantum states: the quantum de Finetti representation}},
  author={Caves, Carlton M and Fuchs, Christopher A and Schack, R{\"u}diger},
  journal={Journal of Mathematical Physics},
  volume={43},
  number={9},
  pages={4537--4559},
  year={2002},
  publisher={American Institute of Physics},
  doi= {https://doi.org/10.1063/1.1494475}
}

@article{chen2022detecting,
  title={Detecting quantum entanglement with unsupervised learning},
  author={Chen, Yiwei and Pan, Yu and Zhang, Guofeng and Cheng, Shuming},
  journal={Quantum Science \& Technology},
  volume={7},
  number={1},
  pages={015005},
  year={2022},
  publisher={IOP Publishing},
  doi = {10.1088/2058-9565/ac310f}
}

@article{divincenzo2003unextendible,
  title={Unextendible product bases, uncompletable product bases and bound entanglement},
  author={DiVincenzo, David P and Mor, Tal and Shor, Peter W and Smolin, John A and Terhal, Barbara M},
  journal={Communications in Mathematical Physics},
  volume={238},
  number={3},
  pages={379--410},
  year={2003},
  publisher={Springer},
  doi = {https://doi.org/10.1007/s00220-003-0877-6}
}

@article{doherty2004complete,
  title={Complete family of separability criteria},
  author={Doherty, Andrew C and Parrilo, Pablo A and Spedalieri, Federico M},
  journal={Physical Review A},
  volume={69},
  number={2},
  pages={022308},
  year={2004},
  publisher={APS},
  doi = {https://doi.org/10.1103/PhysRevA.69.022308}
}

@article{feng2024quantifying,
  title={Quantifying quantum entanglement via machine learning models},
  author={Feng, Changchun and Chen, Lin},
  journal={Communications in Theoretical Physics},
  volume={76},
  number={7},
  pages={075104},
  year={2024},
  publisher={IOP Publishing},
  doi = {10.1088/1572-9494/ad4090}
}

@article{friis2019entanglement,
  title={Entanglement certification from theory to experiment},
  author={Friis, Nicolai and Vitagliano, Giuseppe and Malik, Mehul and Huber, Marcus},
  journal={Nature Reviews Physics},
  volume={1},
  number={1},
  pages={72--87},
  year={2019},
  publisher={Nature Publishing Group UK London},
  doi = {https://doi.org/10.1038/s42254-018-0003-5}
}

@article{greenwood2023machine,
  title={Machine-learning-derived entanglement witnesses},
  author={Greenwood, Alexander CB and Wu, Larry TH and Zhu, Eric Y and Kirby, Brian T and Qian, Li},
  journal={Physical Review Applied},
  volume={19},
  number={3},
  pages={034058},
  year={2023},
  publisher={APS},
  doi = {https://doi.org/10.1103/PhysRevApplied.19.034058}
}

@article{guhne2009entanglement,
  title={Entanglement detection},
  author={G{\"u}hne, Otfried and T{\'o}th, G{\'e}za},
  journal={Physics Reports},
  volume={474},
  number={1-6},
  pages={1--75},
  year={2009},
  publisher={Elsevier},
  doi = {https://doi.org/10.1016/j.physrep.2009.02.004}
}

@inproceedings{gurvits2003classical,
  title={Classical deterministic complexity of Edmonds' problem and quantum entanglement},
  author={Gurvits, Leonid},
  booktitle={Proceedings of the thirty-fifth annual ACM symposium on Theory of computing},
  pages={10--19},
  year={2003},
  doi = {https://doi.org/10.1145/780542.780545}
}

@article{hayden2006aspects,
  title={Aspects of generic entanglement},
  author={Hayden, Patrick and Leung, Debbie W and Winter, Andreas},
  journal={Communications in mathematical physics},
  volume={265},
  number={1},
  pages={95--117},
  year={2006},
  publisher={Springer},
  doi = {https://doi.org/10.1007/s00220-006-1535-6}
}

@article{horodecki2009quantum,
  title={Quantum entanglement},
  author={Horodecki, Ryszard and Horodecki, Pawe{\l} and Horodecki, Micha{\l} and Horodecki, Karol},
  journal={Reviews of modern physics},
  volume={81},
  number={2},
  pages={865--942},
  year={2009},
  publisher={APS},
  doi = {https://doi.org/10.1103/RevModPhys.81.865}
}

@article{Huber2017AME7,
  title     = {Absolutely Maximally Entangled States of Seven Qubits Do Not Exist},
  author    = {Huber, Felix and G{\"u}hne, Otfried and Siewert, Jens},
  journal   = {Physical Review Letters},
  volume    = {118},
  issue     = {20},
  pages     = {200502},
  numpages  = {6},
  year      = {2017},
  month     = {May},
  publisher = {American Physical Society},
  doi       = {10.1103/PhysRevLett.118.200502},
  url       = {https://link.aps.org/doi/10.1103/PhysRevLett.118.200502},
  doi = {https://doi.org/10.1103/PhysRevLett.118.200502}
}

@article{koutny2023deep,
  title={Deep learning of quantum entanglement from incomplete measurements},
  author={Koutn{\`y}, Dominik and Gin{\'e}s, Laia and Mocza{\l}a-Dusanowska, Magdalena and H{\"o}fling, Sven and Schneider, Christian and Predojevi{\'c}, Ana and Je{\v{z}}ek, Miroslav},
  journal={Science Advances},
  volume={9},
  number={29},
  pages={eadd7131},
  year={2023},
  publisher={American Association for the Advancement of Science},
  doi = {10.1126/sciadv.add7131}
}

@article{luo2023detecting,
  title={Detecting genuine multipartite entanglement via machine learning},
  author={Luo, Yi-Jun and Liu, Jin-Ming and Zhang, Chengjie},
  journal={Physical Review A},
  volume={108},
  number={5},
  pages={052424},
  year={2023},
  publisher={APS},
  doi = {https://doi.org/10.1103/PhysRevA.108.052424}
}

@article{pan2024quantifying,
  title={Quantifying entanglement for unknown quantum states via artificial neural networks},
  author={Pan, Guo-Zhu and Yang, Ming and Zhou, Jian and Yuan, Hao and Miao, Chun and Zhang, Gang},
  journal={Scientific Reports},
  volume={14},
  number={1},
  pages={26267},
  year={2024},
  publisher={Nature Publishing Group UK London},
  doi = {https://doi.org/10.1038/s41598-024-76978-7}
}

@article{peres1996separability,
  title={Separability criterion for density matrices},
  author={Peres, Asher},
  journal={Physical Review Letters},
  volume={77},
  number={8},
  pages={1413},
  year={1996},
  publisher={APS},
  doi = {https://doi.org/10.1103/PhysRevLett.77.1413}
}

@article{stempin2026combining,
  title={Combining moment matrices, symmetric extension, and Lov$\backslash$'asz theta: $\backslash$Phi\_ $\{$$\backslash$text $\{$E8$\}$\}$ $ is entangled},
  author={Stempin, Jȩdrzej and Munn{\'e}, Gerard Angl{\`e}s and Llorens, Santiago and Huber, Felix},
  journal={arXiv preprint arXiv:2605.13832},
  year={2026},
  doi = {https://doi.org/10.48550/arXiv.2605.13832}
}

@article{wang2025quantifying,
  title={Quantifying unknown multiqubit entanglement using machine learning},
  author={Wang, Yukun and Wang, Shaoxuan and Xing, Jincheng and Du, Yuxuan and Wu, Xingyao},
  journal={Entropy},
  volume={27},
  number={2},
  pages={185},
  year={2025},
  publisher={MDPI},
  doi = {https://doi.org/10.3390/e27020185}
}

@article{Yu2021marginal,
  title     = {A complete hierarchy for the pure state marginal problem in quantum mechanics},
  author    = {Yu, Xiao-Dong and Simnacher, Timo and Wyderka, Nikolai and Nguyen, H. Chau and G{\"u}hne, Otfried},
  journal   = {Nature Communications},
  volume    = {12},
  number    = {1},
  pages     = {1012},
  year      = {2021},
  month     = {Feb},
  publisher = {Nature Publishing Group},
  doi       = {10.1038/s41467-020-20799-5},
  url       = {https://doi.org}
}

\end{document}